%% file: paper.tex
\pdfoutput=1
\documentclass[letterpaper,twocolumn,10pt]{article}
\usepackage{usenix2019_v3}
\usepackage{tikz}
\usepackage{pifont}
\usepackage{amsmath}
\usepackage{graphicx}
\usepackage{url}
\usepackage{listings}
\usepackage[ruled,vlined,linesnumbered]{algorithm2e}
\usepackage{xspace}
\usepackage{lipsum}
\usepackage{booktabs}
\usepackage{tabularx}
\usepackage{multirow}
\usepackage{siunitx}
\newcommand{\evaltablefont}{\fontsize{6}{7.2}\selectfont}
\newcommand{\evaltablerules}{\setlength{\aboverulesep}{0.4ex}\setlength{\belowrulesep}{0.65ex}%
  \setlength{\cmidrulekern}{0.5em}\setlength{\defaultaddspace}{0.5em}}
\newcommand{\evalnote}[1]{\raisebox{0.25ex}{$#1$}}
\newcommand{\evalblock}[2]{\multicolumn{#1}{@{}l@{}}{\textbf{#2}} \\}
\newcommand{\evalmidhead}[2]{\multirow{#1}{*}[\dimexpr-0.5\aboverulesep-0.5\belowrulesep-0.5\cmidrulewidth\relax]{#2}}
\usepackage[tableposition=top]{caption}
\usepackage{placeins}
\usepackage{enumitem}

\newcommand{\circled}[1]{\ding{\numexpr181+#1\relax}}
\newcommand{\circledw}[1]{\ding{\numexpr171+#1\relax}}
\newcommand{\Sys}{\textup{\textsc{PruneFS}}\xspace}

\newcommand{\Note}[2]{{\color{red}#1 [Note: #2]}}
\author{%
  {\rm Qi Hu$^{1}$, Yifeng Tang$^{1}$, Lin Zhang$^{2}$, Pengji Zhang$^{3}$, Xin Yao$^{1}$,}\\
  {\rm Yuhao Qing$^{1}$, Tianxiang Shen$^{1}$, Dong Huang$^{4}$, Zhuoran Ji$^{5}$,
    Heming Cui$^{1}$}\\[0.6ex]
  $^{1}$The University of Hong Kong\quad $^{2}$Hong Kong University of Science and Technology\\
  $^{3}$Carnegie Mellon University\quad $^{4}$National University of Singapore\quad
  $^{5}$Shandong University}
\date{}

\begin{document}

\title{\Large \bf \Sys: Regeneration-Aware Filesystem Checkpointing for Coding Agents}

\maketitle

\begin{abstract}

Coding agents rely on frequent checkpointing and rollback to recover from errors during long-horizon
tasks. Existing systems often checkpoint every changed file, saving a new copy each time a tool
rewrites it and rapidly inflating storage. In practice, many of these files, such as build
artifacts, can be regenerated by the agent on rollback and need not be checkpointed. However,
omitting these files from checkpoints is difficult, as tools must still read and write them
transparently alongside checkpointed files in the same workspace. Identifying such files is also
hard, since file names and paths do not reveal whether a file is regenerable, and consulting the
agent at every checkpoint is too expensive.

We present \Sys, a regeneration-aware filesystem for coding-agent workspaces. \Sys introduces
selective checkpointing by extending OverlayFS with a checkpointed stack and an unversioned Sidecar
in one namespace, where selected files stay writable outside checkpoints. Using kernel hooks, \Sys
tracks write provenance to identify registered toolchain artifacts and updates Sidecar routes. Since
every route adds lookup overhead, \Sys bounds the routing table and uses cost-aware replacement to
keep frequently rewritten files out of checkpoints. On real coding-agent tasks, \Sys reduces
retained space by an average of 77.1\% compared to state-of-the-art systems, with slightly shorter
checkpoint waits (totaling 1.2\% of run time). Rollbacks rarely require an extra regeneration step,
which takes under 1\% of total task time.\looseness=-1

\end{abstract}

\input{body/introduction}
\input{body/background-and-motivation}
\input{body/design}
\input{body/method2}
\input{body/method3}
\input{body/evaluation}
\FloatBarrier
\input{body/limitations}
\input{body/related-work}
\input{body/conclusion}

\bibliographystyle{plain}
\bibliography{ref}

\end{document}

%% file: body/introduction.tex
\section{Introduction}

Coding agents can solve long-horizon software engineering tasks through iterative reasoning, file
editing, and tool execution~\cite{yao2023react}. Incorrect actions may break the
workspace~\cite{hu2026saber}, and exploring alternative solutions may require revisiting earlier
states~\cite{antoniades2025swesearch,zhou2024lats}, making workspace rollback necessary. Since
agents cannot predict which states they will need to revisit, they checkpoint the workspace
frequently. However, repeatedly saving an evolving workspace incurs substantial storage and runtime
overhead.

Existing workspace checkpointing systems differ in how much data they need to save at each
checkpoint. Full-copy checkpointing~\cite{yan2025fault} saves the entire workspace,
including unchanged files. In contrast, recent agent checkpointing
systems~\cite{dong2026deltabox,xu2026statefork,contextfs,wu2026crab,guo2026planarian} adopt
incremental checkpointing, leveraging copy-on-write
filesystems~\cite{overlayfs,Bonwick2003ZFS} to share unchanged files across checkpoints and save
only what changes.

\begin{figure}[t]
  \centering
  \includegraphics[width=0.985\columnwidth]{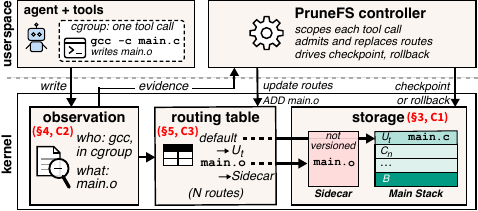}
  \caption{\Sys architecture. The kernel observes who writes each file and routes writes to the
  checkpointed Main Stack or unversioned Sidecar. The controller updates routes from this evidence
  and drives checkpoints and rollbacks.}
  \label{fig:arch}
\end{figure}

However, incremental checkpointing still saves every version of frequently rewritten files. In agent
workspaces, many of these files are build artifacts, which account for nearly two-thirds of disk
growth in build-heavy workloads (\S\ref{ssec:motivation}). These artifacts can be regenerated from
preserved files, but simply replaying their generation commands may leave them inconsistent with
other retained files~\cite{lamb2022reproducible,ren2018reploc}. For example, when an agent builds
SQLite with coverage instrumentation, \texttt{gcc} gives each build a new stamp~\cite{gcc-gcov}, so
recompiling invalidates previously saved coverage data. Coding agents offer a new capability: they
can use task context and tool feedback to regenerate missing files and resolve such inconsistencies
without predefined recovery procedures. This allows the filesystem to decide what to preserve
without encoding how to regenerate it. Since rollbacks are far rarer than checkpoints, omitting
these artifacts trades recurring storage for occasional regeneration.

To this end, we present \Sys, a regeneration-aware filesystem that introduces \emph{selective
checkpointing} for coding-agent workspaces, omitting regenerable files while retaining others
(Figure~\ref{fig:arch}). Realizing selective checkpointing efficiently and correctly raises three
challenges.

The first challenge is to \textbf{support file-level selective checkpointing while ensuring
transparent file access and consistent rollback}. Checkpointing entire copy-on-write layers or
volumes makes it difficult to exclude individual files. Moreover, omitted and retained files are
interleaved in the same directory tree and must remain transparently accessible even when stored
separately. Worse, because files can transition between retained and omitted, earlier checkpoints
may hold stale versions. Discarding their current copies on rollback silently exposes these stale
versions to tools. \Sys addresses these problems by extending OverlayFS, which container sandboxes
already use, with two branches: a checkpointed \emph{Main Stack} and an independently writable
\emph{Sidecar} for omitted files. A routing table assigns each path to either branch within a
unified namespace (Figure~\ref{fig:arch}, C1). A \emph{masked rollback} restores the Main Stack,
clears the Sidecar, and masks obsolete versions, ensuring that omitted files are absent rather than
stale so that agents can regenerate them as needed.

The second challenge is to \textbf{identify regenerable files correctly and efficiently}.
Pattern-based exclusion, such as \texttt{.gitignore} in Git~\cite{git}, is unreliable because agents
may edit files in build directories and toolchains may generate files that look like sources.
Alternatively, using an LLM to select files for exclusion would incur additional latency and token
costs at every checkpoint, even though most checkpoints are never restored. \Sys instead relies on
write provenance, observing that artifacts of registered toolchains (e.g., \texttt{rustc}) can be
regenerated from preserved files. A kernel hook records the writing program and associated tool call
for each write (Figure~\ref{fig:arch}, C2). Inspired by taint tracking~\cite{enck2014taintdroid},
\Sys sets a \emph{retention mark} on any file written outside a registered toolchain invocation
within a tool call, avoiding the need to maintain complete write histories. After each tool call,
newly created, unmarked files qualify for Sidecar admission, while marked Sidecar files return to
the Main Stack.

The third challenge is to \textbf{maximize checkpoint storage savings while bounding the overhead of
tracking omitted files}. Each tracked path adds lookup and metadata overhead, making it too costly
to track every eligible file. Bounding the table therefore requires deciding which eligible files to
keep, as each file's saving depends on its size and future rewrites. Traditional policies such as
FIFO and LRU rank entries by arrival or recent access, capturing neither this saving nor the
asymmetry between replacement errors. A \emph{wrong eviction} returns subsequent versions of a file
to checkpoints, a loss that grows with each rewrite, whereas a \emph{wrong admission} merely
occupies a slot that could yield greater savings. \Sys therefore gives its routing table a fixed
capacity (Figure~\ref{fig:arch}, C3) and introduces \emph{cost-aware route replacement}, which
predicts a replacement's gain and loss from file sizes and rewrite histories. Its asymmetric
cost-benefit model penalizes wrong evictions more than wrong admissions and prioritizes files with
higher expected storage savings.

This work makes the following major contributions:
\begin{itemize}[leftmargin=1.2em, topsep=4pt, itemsep=2pt, parsep=0pt]
    \item We present the architecture of \Sys, in which a checkpointed Main Stack and an unversioned
      Sidecar share one namespace and a masked rollback keeps obsolete versions of omitted files
      hidden (\S\ref{sec:overview}).
    \item We design provenance-based Sidecar admission, which condenses runtime write provenance
      into retention marks and decides what to omit without model inference (\S\ref{sec:method2}).
    \item We design cost-aware route replacement, which bounds the routing table and decides
      replacements with an asymmetric cost-benefit model over rewrite history (\S\ref{sec:method3}).
\end{itemize}

We implement \Sys as a Linux kernel module that extends OverlayFS and evaluate it on real
coding-agent tasks (\S\ref{sec:eval}). Compared with state-of-the-art checkpointing
systems~\cite{wang2026branchfs,dong2026deltabox,contextfs,wu2026crab}, \Sys reduces the total space
retained for checkpointing by 77.1\% on average. By overlapping checkpointing with model inference,
it keeps checkpoint waits to only 1.2\% of run time, on par with these systems. Rollbacks rarely
need an extra regeneration step, which takes under 1\% of run time, and task completion stays the
same.

%% file: body/background-and-motivation.tex
\section{Background and Motivation}

\subsection{Agent Execution and Workspace Rollback}

\begin{figure}[t]
  \centering
  \begin{minipage}[t]{0.515\columnwidth}
    \vspace{0pt}\centering
    {\footnotesize\sffamily\bfseries (a) End-of-run disk growth}\par\vspace{3pt}
    \input{tables/motivation-retention}
  \end{minipage}\hfill
  \begin{minipage}[t]{0.455\columnwidth}
    \vspace{0pt}\centering
    {\footnotesize\sffamily\bfseries (b) Poco checkpoint history}\par\vspace{3pt}
    \includegraphics[width=\linewidth]{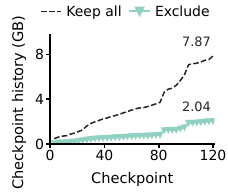}
  \end{minipage}
  \caption{Disk growth with every changed file kept (Keep all) and with build artifacts excluded
  (Exclude). Keep all saves each artifact about 7$\times$, and 85\% of these copies are outdated.}
  \label{fig:motivation}
\end{figure}

A coding agent alternates between model inference and tool calls~\cite{yao2023react}. The model
chooses the next action, and a tool call executes it in the sandbox and returns the result to the
model. A single tool call often spans many processes and writes. For example, after editing
\texttt{main.c}, the agent runs \texttt{make}, which starts one compiler per source file and
produces object files and the executable. The agent sees only what the command prints, not the
tool-generated files left in the workspace.

An error may surface only several tool calls after the faulty edit~\cite{hu2026saber}, and
search-based agents deliberately revisit intermediate
states~\cite{antoniades2025swesearch,zhou2024lats}. Coding agents therefore support rolling back the
workspace to an earlier state. Claude Code~\cite{claudecode-ckpt} and Aider~\cite{aider-git} record
files changed by their edit tools, while Gemini CLI~\cite{gemini-ckpt} and Cline~\cite{cline-ckpt}
snapshot the worktree. Tool calls also modify files these mechanisms miss, such as generated
outputs, so a restore must cover the entire workspace. Since the target state is not known in
advance, agent systems take a checkpoint after every tool call~\cite{dong2026deltabox,wu2026crab}.

\subsection{Layered Filesystems and Checkpointing}
\label{ssec:bg-layered}

Layered filesystems checkpoint a workspace without copying unchanged files.
OverlayFS~\cite{overlayfs}, a layered filesystem in Linux, merges one writable upper layer with one
or more read-only lower layers into a single directory view. On lookup, an upper-layer entry hides
any lower-layer entry with the same name, while directories merge entries across layers. Modifying a
lower-layer file triggers a \emph{copy-up} into the upper layer before writing, leaving the lower
layer unchanged. Deleting a lower-layer file hides it with a \emph{whiteout} in the upper layer.

Agent sandboxes such as DeltaBox~\cite{dong2026deltabox} (via DeltaFS) and
StateFork~\cite{xu2026statefork} build checkpoints on OverlayFS layers. A checkpoint freezes the
current upper layer as a new read-only layer and creates an empty upper layer above it. A restore
switches back to the target checkpoint's layer chain beneath a fresh upper layer. Both operations
use \emph{dynamic layer switching}~\cite{dong2026deltabox}, an extension that lets OverlayFS replace
layers while mounted. Open files referencing the replaced layers must be closed first, or the switch
fails with \texttt{EBUSY}~\cite{aufs}. Freezing a layer copies no data and shares unchanged files
across checkpoints, but overwriting a file in a frozen layer triggers a copy-up and keeps both
versions. Across repeated tool calls, these copies accumulate in the checkpoint history.

\subsection{Motivation}
\label{ssec:motivation}

Much of this accumulated history does not need to be saved. An agent workspace holds both edits that
must be kept (e.g., source changes) and files that tools can regenerate after a restore (e.g., build
artifacts, preprocessed data, and generated configurations). Layered checkpoints treat both alike,
saving a new version of every modified file at each checkpoint. Keeping selected regenerable files
live in the workspace but outside checkpoint history avoids repeated copy-up and storage growth,
trading them for regeneration on rollback.

To quantify this overhead, we replayed sequences of edits, builds, and tests on five projects
(\S\ref{sec:eval}), comparing full retention with excluding regenerable build artifacts.
Figure~\ref{fig:motivation}(a) shows a 65.4\% reduction in total disk growth, including live
artifacts and filesystem metadata outside checkpoints. Under full retention, the excluded artifacts
occupy 13.3\,GB of checkpoint history, while keeping them live takes only 1.9\,GB. Each artifact is
thus saved about 7$\times$ on average, and 85\% of these copies are outdated.
Figure~\ref{fig:motivation}(b) illustrates this gap on the Poco C++ codebase~\cite{poco}, where
repeated updates and checkpoints make the full history grow steadily.

Developers already exclude regenerable files from history with coarse ignore rules in
Git~\cite{git}. Finer-grained exclusion, however, complicates manual regeneration because files
depend on different tools and sources, and the files needed after a restore vary with the task.
Coding agents remove this barrier. Given a consistent restored workspace, an agent uses task context
and feedback to identify missing files, locate their preserved sources, regenerate what is needed,
and adapt on failure without developers pre-specifying regeneration steps.

However, consulting the agent at every write or checkpoint to realize these savings would add
excessive inference overhead, and most checkpoints are never restored. The filesystem must therefore
decide on its own which files to exclude, handle accesses and checkpoints without inference, and
restore a consistent workspace on rollback, raising three challenges.

\textbf{Transparent access and consistent rollback.} Existing tools should read and write all files
in one namespace without knowing which files are retained. Keeping omitted files writable in place
outside the versioned layers calls for a separate writable area, with clear rules for path ownership
and write placement. On rollback, deleting an omitted file can expose an older copy in a frozen
layer, which tools may mistake for a valid one. Recovery must restore saved edits and keep omitted
files absent until regenerated.

\textbf{Dynamic and conservative retention decisions.} A file's path alone cannot establish whether
it can be regenerated. A tool may generate source code, and an agent may later edit a generated file
in ways that rebuilding cannot reproduce. Omission therefore depends on which program issued each
write. Files with uncertain provenance must be retained, and an omitted file edited by the agent
must return to versioned storage before the next checkpoint. These decisions must avoid repeated
model calls and costly file inspection.

\textbf{Bounded management overhead.} Tracking omitted paths adds lookup work and checkpoint
metadata, so the filesystem must bound the number it tracks. Once this budget is full, omitting a
new file may require returning another to versioned storage. Retaining successive versions of a
small, frequently rebuilt file can cost more space than omitting a large file written once saves.
With future rewrites uncertain, replacement must weigh the expected savings from the new file
against the cost of retaining the displaced one.

%% file: tables/motivation-retention.tex
  \centering
  \footnotesize
  \setlength{\tabcolsep}{0.8pt}
  \begin{tabular*}{\linewidth}{@{\extracolsep{\fill}}lrrr@{}}
    \toprule
    & \multicolumn{2}{c}{Growth (GB)} & Saved \\
    \cmidrule(lr){2-3}
    Project & Keep all & Exclude & (\%) \\
    \midrule
    Poco    &  7.875 & 2.693 & 65.8 \\
    git     &  5.257 & 0.705 & 86.6 \\
    ripgrep &  3.808 & 2.548 & 33.1 \\
    fmt     &  0.385 & 0.057 & 85.2 \\
    zstd    &  0.133 & 0.043 & 67.9 \\
    \bottomrule
  \end{tabular*}

%% file: body/design.tex
\section{\Sys Architecture}
\label{sec:overview}
\label{sec:method1}

\subsection{Overview}
\label{ssec:overview}

\Sys separates the workspace into two branches: the Main Stack and the \emph{Sidecar}. The Main
Stack checkpoints files that must be kept across rollbacks, including sources, agent edits, and
other retained outputs. The Sidecar holds selected regenerable outputs (such as object files)
outside checkpoint history while keeping them available during execution. \Sys extends OverlayFS
with dynamic layer switching (\S\ref{ssec:bg-layered}) to present both branches under one mount
point (Figure~\ref{fig:arch}). Tools access this unified namespace without knowing which branch
holds each file. Building on OverlayFS lets \Sys run on standard filesystems and integrate with
container sandboxes~\cite{dong2026deltabox}, without requiring specialized ones like
ZFS~\cite{Bonwick2003ZFS} or incurring FUSE~\cite{vangoor2017fuse} overhead (\S\ref{sec:eval}).

\Sys consists of a user-space controller and two kernel components: an observation hook and a
routing table. The controller runs each tool call in a dedicated control group (cgroup), so all
child processes spawned by the call belong to that cgroup. The hook uses this cgroup to link each
write to its tool call and record the writing executable and path. On the same write path, the
kernel checks the routing table to choose the target branch. Paths routed to the Sidecar go there
directly, while all other writes, including new files, land in the Main Stack's writable layer for
checkpointing (\S\ref{ssec:two-branch}).

After a tool call completes, the controller proposes route updates from the evidence without agent
inference (\S\ref{sec:method2}), and the kernel applies them by moving affected files between
branches. To bound lookup and metadata overhead, the routing table has a fixed capacity. When it is
full, a replacement policy selects which eligible outputs stay in the Sidecar (\S\ref{sec:method3}).
The controller then triggers a checkpoint, which freezes only the Main Stack's writable layer
(\S\ref{ssec:publish}). Route updates and checkpointing can overlap with model inference, as long as
they finish before the next tool call. On rollback, the controller restores the Main Stack to a
target checkpoint, clears the Sidecar, and masks obsolete lower-layer versions, and the agent then
regenerates the omitted files it needs (\S\ref{ssec:sidecar-restore}).

\textbf{Guarantees.} \Sys enforces \emph{conservative omission} and prevents stale versions from
reappearing after rollback through two properties. First, a file qualifies for omission only if it
is created during a tool call and every write comes from a registered toolchain within a tool call.
Files with unknown histories or writes outside this scope stay in the Main Stack, and omitted files
later edited by the agent return before the next checkpoint (\S\ref{sec:method2}). Second, rollback
masks obsolete lower-layer versions so no stale copy of an omitted file reappears, leaving the agent
to regenerate it from restored files (\S\ref{ssec:sidecar-restore}).

\subsection{Sidecar Design}
\label{ssec:two-branch}

The Main Stack uses the OverlayFS structure (\S\ref{ssec:bg-layered}), with a writable upper layer
$U_t$, frozen checkpoint layers $C_n, \ldots, C_0$, and a base layer $B$. The Sidecar needs separate
writable storage outside checkpoint history that supports efficient file access and a single,
unambiguous view of each path.

The most direct approach is to add the Sidecar as another layer, but both placements have drawbacks.
(1)~\emph{Placing it at the bottom, beside the base layer $B$.} The lower layers of OverlayFS are
read-only. Even if made writable there, each checkpoint would add another layer above it. Lookups
would have to traverse these layers before reaching the Sidecar, so their cost would grow with
checkpoint depth. (2)~\emph{Adding a writable layer beside $U_t$.} The same path may then exist in
both layers, and layer order alone cannot decide which copy is visible or where a write goes.

\begin{figure}[t]
  \centering
  \includegraphics[width=0.985\columnwidth]{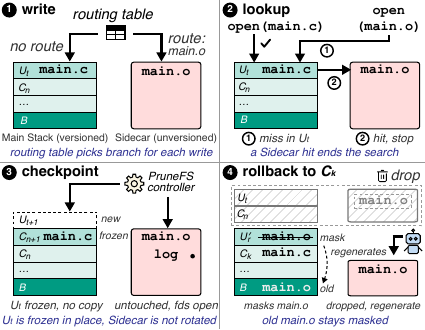}
  \caption{Writes, lookups, checkpoints, and rollback to $C_k$ for a retained file (\texttt{main.c})
  and an omitted file (\texttt{main.o}), with upper layer $U$, frozen layers $C$, and base layer
  $B$.}
  \label{fig:main}
\end{figure}

\Sys therefore places the Sidecar outside the Main Stack and uses a routing table to assign paths to
branches (Figure~\ref{fig:main}, write). Each route covers a file or a subtree, with per-file
exceptions when a file in a routed subtree requires retention (\S\ref{ssec:rule}). Each path has one
active branch, which determines where writes go and how the file is accessed.

\textbf{Fast lookups.} On each access, \Sys matches the path against a routing table of at most $N$
slots to determine branch ownership, bounding matching cost (\S\ref{sec:method3}), and caches the
result in the inode until a route update invalidates it. A lookup checks the writable upper layer
$U_t$ first so active Main Stack writes take precedence. For a Sidecar-routed path, a miss in $U_t$
(Figure~\ref{fig:main}, lookup \circledw{1}) checks the Sidecar next and stops on a hit
(\circledw{2}) without searching frozen lower layers, falling through to $C_n, \ldots, B$ only on a
miss with no mask (\S\ref{ssec:sidecar-restore}). Sidecar hits therefore do not depend on checkpoint
depth.

\subsection{Selective Checkpointing}
\label{ssec:publish}

A checkpoint preserves only the Main Stack. Before the freeze, the controller applies route updates,
and the kernel moves files that change branches. Newly selected outputs move from $U_t$ into the
Sidecar, while files requiring retention return to $U_t$. The controller saves the updated routing
table with the checkpoint so these routes can be restored later. The kernel then freezes $U_t$ in
place as $C_{n+1}$ and creates an empty $U_{t+1}$ above it (Figure~\ref{fig:main}, checkpoint). This
switch does not copy file data. All Main Stack files must be closed before the switch; otherwise,
checkpointing fails with \texttt{EBUSY} (\S\ref{ssec:bg-layered}).

The Sidecar stays writable across checkpoints, so its contents are updated in place without copy-up
from checkpoint layers. Because the layer switch neither freezes nor replaces this branch, a Sidecar
file such as \texttt{log} in Figure~\ref{fig:main} can stay open while a checkpoint completes.

\subsection{Masked Rollback}
\label{ssec:sidecar-restore}
\label{ssec:freeze}
\label{ssec:quiescence}

A masked rollback to $C_k$ begins with a restore, which returns the Main Stack to $C_k$ and resets
the Sidecar. Unlike checkpointing, the restore requires all files in both branches to be closed. The
kernel drops layers above $C_k$ and creates a new writable layer $U'_r$ (Figure~\ref{fig:main},
rollback). Because the Sidecar holds only the latest omitted files, the kernel first clears the
routing table so the old Sidecar contents become unreachable, and the controller then deletes them.
Clearing the table first lets the controller safely retry an interrupted cleanup.

Clearing the Sidecar alone is not enough, because lower layers may still hold obsolete versions. For
example, a prebuilt workspace may already contain \texttt{main.o} in $B$, which remains there after
a later build regenerates it into the Sidecar. Without masking, a lookup after the restore falls
through to $B$ and returns this stale copy. Guided by $C_k$'s saved routing table
(\S\ref{ssec:publish}), the kernel writes whiteout \emph{masks} into $U'_r$ to hide such versions
(the struck-out \texttt{main.o} in Figure~\ref{fig:main}), and the controller then reinstalls
$C_k$'s routes. These masks leave frozen layers unchanged and persist across later checkpoints and
route changes because they are stored in the Main Stack.

After the restore, retained files match their state at $C_k$, and the Sidecar is empty. The agent
regenerates omitted files as needed from restored files, and the restored routes direct them to the
Sidecar (\S\ref{ssec:eval-tasks}). Because the agent determines the required regeneration steps,
\Sys does not need to record or replay the original generation commands.

%% file: body/method2.tex
\section{Provenance-Based Sidecar Admission}
\label{sec:method2}

\begin{figure*}[t]
  \centering
  \includegraphics[width=0.985\textwidth]{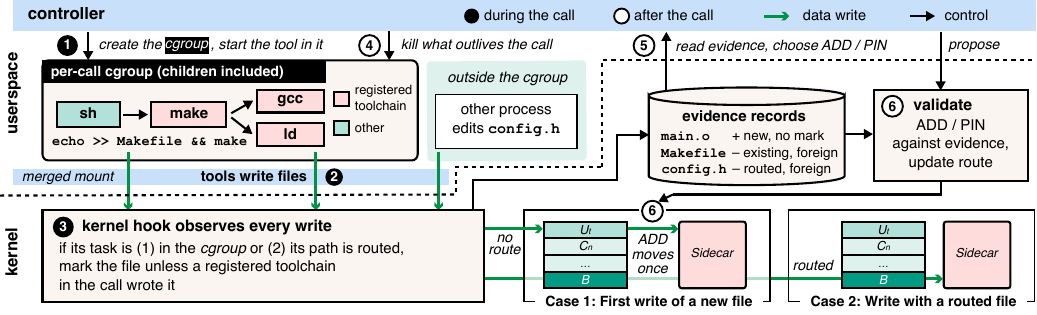}
  \caption{A tool call in \Sys. Black steps run during the call and white steps after it. The
  first write of a new file lands in $U_t$, and the file moves into the Sidecar once its ADD is
  accepted (Case~1). Later writes go to the Sidecar directly (Case~2).}
  \label{fig:observe}
\end{figure*}

The routing table sends regenerable outputs to the Sidecar (\S\ref{ssec:two-branch}), but \Sys must
still decide which files can be omitted. Two direct approaches exist. (1)~\emph{Specifying path
patterns, such as \texttt{*.o} or \texttt{build/} in a build.} This fails because names and paths do
not tell whether a file can be regenerated (\S\ref{ssec:motivation}). An agent may edit a file under
\texttt{build/}, and a code generator may write \texttt{.cc} files that look like
sources~\cite{paszke2019pytorch}. (2)~\emph{Letting the agent name the files that can be omitted.}
This requires a model call at every checkpoint, and the agent sees only what a command prints, not
the files it created or modified.

\Sys therefore makes the decision in the filesystem and bases it on \emph{write provenance}, that
is, the writer that the kernel sees at each write (Figure~\ref{fig:observe}).

\subsection{Eligibility Criterion}
\label{ssec:scope}

\Sys first needs the provenance of each write, starting with whether its writer belongs to a tool
call. The process that starts the call is not enough, because a tool starts further processes whose
writes belong to the same call, as when \texttt{make} starts one compiler per source file. \Sys
therefore delimits a call with a cgroup, in which processes remain across \texttt{fork} and
\texttt{exec}. The agent framework notifies the controller when each tool call starts, and the
controller creates a dedicated cgroup inside the agent's sandbox to run the tool
(Figure~\ref{fig:observe}, \circled{1}). After the call returns, the controller terminates the
processes left in the cgroup (\circledw{4}) and reads the evidence.

In addition, the kernel must determine whether the writer is a \emph{registered toolchain}, that is,
a program whose output can be regenerated, such as a compiler or a build system. \Sys ships a list
of common toolchains, and when the sandbox starts, the controller registers with the kernel those in
the sandbox image (the pink processes in Figure~\ref{fig:observe}). Shells and interpreters are not
listed, because their writes depend on the script they run. Thus, \Sys treats a file created within
a tool call and written only by registered toolchains as regenerable and places it in the Sidecar.
For example, \texttt{main.o} is written only by \texttt{gcc} and enters the Sidecar, whereas
\texttt{Makefile} is appended to by \texttt{sh} and stays in the Main Stack.

\subsection{Retention Marks}
\label{ssec:evidence}
\label{ssec:interval}

Even a file that a registered toolchain generated may later be modified by other tools or by
external programs. \Sys must therefore confirm that every write to a file comes from a registered
toolchain. However, keeping the complete write history of every file is too costly. Inspired by
taint tracking~\cite{enck2014taintdroid}, \Sys instead puts a \emph{retention mark} on files. A file
is marked as soon as one write to it does not come from a registered toolchain within a tool call,
and the mark then propagates with the file until it is cleared after a checkpoint. A marked file
must stay in the Main Stack. The criterion thus reduces to a single lookup. A file created
within a tool call and carrying no mark may enter the Sidecar.

\textbf{Sources of marks.} The kernel hook checks every write within a tool call, as well as writes
from outside the call to files in the Sidecar, and decides from the cgroup and executable of the
writing process whether to mark the file (Figure~\ref{fig:observe}, \circled{2}\circled{3}). Two
cases require a mark. (1)~The write is a \emph{foreign write}, that is, the writing process is
outside the cgroup of the tool call or its executable is not a registered toolchain, as when
\texttt{sh} appends to \texttt{Makefile}. (2)~The kernel cannot determine the writer, as with a
write through a shared writable mapping. The kernel keeps the marks in \emph{evidence records}.

\textbf{Propagation.} A mark propagates only with the file itself, so when a file is renamed or
linked, the new name inherits the mark. Only inside a routed subtree, when a write cannot be
attributed to a specific file, does the mark widen to the whole subtree. Unlike in taint tracking,
marks do not propagate between files. A file that a toolchain writes after reading a marked file
carries no mark, because the input itself is retained in the checkpoint and the output can still be
regenerated. The kernel thus needs no tracking of data flow inside processes and makes one decision
per write. This decision also considers only the writing process and is not inherited from a parent,
so a write by an \texttt{sh} that \texttt{make} started is a foreign write.

\textbf{Clearing.} Marks need to be kept only until the next checkpoint. At that point, the marked
files are frozen into the Main Stack and their marks are dropped, so every file that remains in the
Sidecar is written entirely by toolchains. A file in the Main Stack can enter the Sidecar afterwards
only if a toolchain replaces it, by deleting it and creating a new file under the same name or by
renaming a temporary file over it. The obsolete version is hidden by a mask at a rollback
(\S\ref{ssec:sidecar-restore}). Overwriting or truncating the file in place does not count as
creating it, because the kernel cannot confirm that all of the old content has been replaced, and
the file stays in the Main Stack. Assemblers and linkers delete an old output before writing a new
one, so incremental build artifacts enter the Sidecar.

\begin{table}[t]
  \centering\footnotesize
  \caption{Evidence records of three files from Figure~\ref{fig:observe}.
  The last row gives the routing-table operation for each result (\S\ref{ssec:rule}).}
  \label{tab:evidence}
  \setlength{\tabcolsep}{3.5pt}
  \begin{tabular}{@{}lccc@{}}
    \toprule
    \textbf{Evidence record} & \texttt{main.o} & \texttt{Makefile} & \texttt{config.h} \\
    \midrule
    \multicolumn{4}{@{}l}{\emph{Positive: all must hold}} \\
    \quad created within a tool call      & yes & no & earlier \\
    \quad written by a toolchain          & \texttt{gcc} & -- & -- \\
    \addlinespace[2pt]
    \multicolumn{4}{@{}l}{\emph{Negative (retention marks): none may be set}} \\
    \quad foreign write                   & -- & \texttt{sh} & other process \\
    \quad writer undetermined             & -- & -- & -- \\
    \midrule
    \textbf{Result} & to Sidecar & stays in $U_t$ & back to $U_t$ \\
    \textbf{Operation} & ADD & none (retain) & PIN \\
    \bottomrule
  \end{tabular}
\end{table}

Finally, \Sys checks the marks after a tool call ends and before the checkpoint
(Table~\ref{tab:evidence}). A file that a toolchain created and that carries no mark, such as
\texttt{main.o}, is added to the routing table and moved into the Sidecar. A marked file outside the
Sidecar, such as \texttt{Makefile}, stays in the writable layer $U_t$ of the Main Stack and is
frozen with it. A marked Sidecar file, such as a \texttt{config.h} edited by another process, is
moved back to $U_t$ before the freeze. An unnecessary mark thus costs only space and loses no agent
write.

\subsection{Route Update}
\label{ssec:rule}
\label{ssec:admission}
\label{ssec:walkthrough}

Moving a file into the Sidecar or back to the Main Stack changes the routing table through two
operations, which the controller issues after a tool call ends and the kernel executes after
checking them against its own evidence records (Figure~\ref{fig:observe}, \circledw{5}\circledw{6}).
\emph{ADD} adds a route for an unmarked file that a toolchain created, and \emph{PIN} moves a marked
file from the Sidecar back to $U_t$ and routes it to the Main Stack.

\textbf{Dynamic subtree merging.} A build often generates many files in one directory, and a route
for each of them would soon exhaust the routing table. Therefore, when a toolchain creates a whole
directory within a tool call, the kernel merges the files under it into a single subtree route,
which takes one evidence record and one ADD (\S\ref{ssec:eval-replacement}). If a file in the
subtree is later marked, a PIN moves only this file back to $U_t$ as an exception.

\textbf{Moving files.} A new file has no route when it is first written and therefore lands in
$U_t$. Once its ADD is accepted, the kernel moves it from $U_t$ into the Sidecar via a single rename
that copies no data, once per admission (Figure~\ref{fig:observe}, Case~1). Later writes go to the
Sidecar directly (Case~2).

\textbf{Overlapping with model inference.} Evidence analysis, route updates, and the checkpoint all
take place after a tool call, so waiting for them would delay every call. \Sys instead overlaps them
with model inference. When a tool call returns, the agent passes the result to the model at once,
and \Sys only has to finish this work before the next tool call starts, which adds almost no agent
wait (\S\ref{ssec:eval-checkpoint}).

%% file: body/method3.tex
\section{Cost-Aware Route Replacement}
\label{sec:method3}

The routing table cannot grow without limit, because every route adds work to file lookups
(\S\ref{ssec:two-branch}) and takes storage space as it is saved with every checkpoint
(\S\ref{ssec:publish}). \Sys therefore gives the table a capacity of $N$ slots, one per route.
However, even with dynamic subtree merging (\S\ref{ssec:rule}), a large build may still need more
than $N$ routes. For example, a build of Poco adds 1,181 eligible files to existing directories, one
route each. Once the table is full, \Sys decides whether to replace an existing route with a new
file, using an asymmetric model of the value and the loss of a replacement.

\begin{figure}[!ht]
  \centering
  \includegraphics[width=0.985\columnwidth]{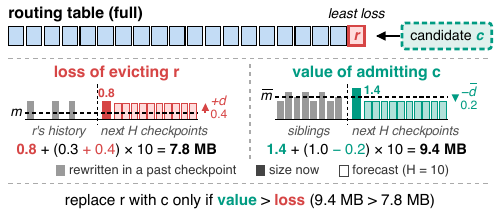}
  \caption{One replacement decision ($H = 10$). The forecast for route $r$ is raised by its
  deviation $d$, and that for candidate $c$ is lowered by the deviation $\bar{d}$ of its
  siblings.}
  \label{fig:replace}
\end{figure}

Traditional replacement algorithms such as FIFO and LRU~\cite{belady1966study,mattson1970evaluation}
do not suit route replacement, because they order entries by arrival or by the latest access,
whereas what a route is worth depends on the bytes that it keeps out of the checkpoint history. A
direct improvement is to take the file size into account and to replace a route only when the new
file, the \emph{candidate}, is larger than the file whose route it evicts. However, replacing
by size can make two kinds of errors. (1)~\emph{A wrong admission} admits a large file that is never
rebuilt again. Even if this file stayed in the Main Stack, it would be saved in only one checkpoint,
so the route in this slot saves only this one copy and occupies the slot from then on. (2)~\emph{A
wrong eviction} evicts a small file that every build rebuilds. Once it is back in the Main Stack,
every rebuild produces a new copy, and each later checkpoint has to save one.

\newcommand{\algnote}[1]{\textcolor{blue!65!black}{\textnormal{#1}}}
\SetAlFnt{\small} \SetAlCapFnt{\small} \SetAlCapNameFnt{\small}
\begin{algorithm}[t]
  \DontPrintSemicolon
  \SetArgSty{textnormal}
  \SetCommentSty{algnote}
  \SetKwInput{Input}{Input}
  \SetKwInput{Params}{Parameters}
  \SetKwComment{Note}{// }{}
  \caption{Cost-aware route replacement}
  \label{alg:replace}
  \Input{routing table $R$, candidates $C$}
  \Params{$\alpha = 0.3$, $H = 10$}
  \Note{Update the history of every route}
  \ForEach{route $r \in R$}{
    $x \gets \mathit{size}(r)$ if $r$ was rewritten, else $0$\; \label{ln:rep-x}
    $d_r \gets \alpha \cdot |x - m_r| + (1-\alpha) \cdot d_r$ \Note*[r]{deviation}
    $m_r \gets \alpha \cdot x + (1-\alpha) \cdot m_r$ \Note*[r]{mean} \label{ln:rep-m}
  }
  \ForEach{candidate $c \in C$ while $R$ is full}{
    \Note{Value of $c$, forecast low from its siblings}
    $S \gets$ the siblings of $c$, in its directory with its extension\; \label{ln:rep-sib}
    $\bar{m}, \bar{d} \gets$ averages of $m$ and $d$ over $S$, $0$ if $S$ is empty\;
      \label{ln:rep-avg}
    $\mathit{value} \gets \mathit{size}(c) + \max(0,\ \bar{m} - \bar{d}) \cdot H$\;
      \label{ln:rep-value}
    \Note{Loss of every route, forecast high}
    \ForEach{route $r \in R$}{
      $\mathit{loss}_r \gets \mathit{size}(r) + (m_r + d_r) \cdot H$\; \label{ln:rep-loss}
    }
    $v \gets$ the route with the least loss\; \label{ln:rep-victim}
    \If{$\mathit{value} > \mathit{loss}_v$}{
      evict $v$, admit $c$, and set $m_c, d_c \gets \alpha \cdot \mathit{size}(c)$\;
      \label{ln:rep-keep}
    }
  }
\end{algorithm}

\Sys therefore replaces a route only when the value of admitting the candidate exceeds the loss of
evicting the route (Figure~\ref{fig:replace}). For both the candidate and the route, the value or
the loss covers not only the current size of the file but also the size of each of its rewrites in
the next $H$ checkpoints. However, these rewrites are unknown at replacement time, so \Sys forecasts
them from history. For an existing route $r$, the controller records at every checkpoint how many
bytes of its file were rewritten and derives two exponentially weighted moving averages with weight
$\alpha$ on the latest checkpoint, the mean $m_r$ and deviation $d_r$ of this byte count
(Algorithm~\ref{alg:replace}, lines~\ref{ln:rep-x}--\ref{ln:rep-m}). A newly created candidate $c$
has no history, so \Sys uses existing routes in the same directory with the same extension, its
\emph{siblings}, and averages their means and deviations as $\bar{m}$ and $\bar{d}$
(lines~\ref{ln:rep-sib}--\ref{ln:rep-avg}).

A forecast is never exact, and a wrong eviction costs more than a wrong admission, as it adds a copy
to every later checkpoint, whereas a wrong admission only holds a slot. \Sys therefore prefers to
replace less and adjusts both forecasts by the deviation, which raises the loss and lowers the value
(lines~\ref{ln:rep-value}--\ref{ln:rep-loss}), and obtains
\begin{equation}
  \begin{aligned}
    \mathit{value} &= \mathit{size}(c) + \max(0,\ \bar{m} - \bar{d}) \cdot H, \\
    \mathit{loss}_r &= \mathit{size}(r) + (m_r + d_r) \cdot H.
  \end{aligned}
  \label{eq:replace}
\end{equation}
\Sys takes the route $r$ with the least loss and replaces it with $c$ only when
$\mathit{value}$ exceeds this loss (lines~\ref{ln:rep-victim}--\ref{ln:rep-keep}).

Figure~\ref{fig:replace} shows an example with $H = 10$. Route $r$ (0.8\,MB) was rebuilt in only
three of the last eight checkpoints, which raises its forecast from $m_r = 0.3$ to 0.7\,MB and its
loss to 7.8\,MB. The siblings of $c$ (1.4\,MB) are rebuilt steadily, which lowers its forecast only
from $\bar{m} = 1.0$ to 0.8\,MB for a value of 9.4\,MB, so $c$ replaces $r$. If $c$'s siblings were
generated only once by a full build, $\bar{d}$ would exceed $\bar{m}$ and the value would be just
1.4\,MB, so \Sys would not replace $r$.

%% file: body/evaluation.tex
\section{Evaluation}
\label{sec:eval}

\textbf{Testbed.} Experiments run on eight identical servers, each with a 3.9\,GHz Intel Xeon
E3-1280 v6 (4 cores, 8 threads), 64\,GB RAM, and a 7,200\,rpm SATA disk with ext4. Each run uses a
separate KVM virtual machine (QEMU 8.2.2) with 8 vCPUs and 48\,GB RAM, running Debian 13 with Linux
6.12.90. The filesystem under test uses a dedicated, preallocated virtio-blk disk. \Sys extends
OverlayFS through a kernel module in the guest, with $N=128$ routing slots and the replacement
parameters in Algorithm~\ref{alg:replace}. Coding agents assisted with the implementation, which the
authors reviewed and tested.

\textbf{Baselines.} We compare \Sys with execution without checkpointing (NoCP) and four
checkpointing systems. BranchFS~\cite{wang2026branchfs} is a FUSE~\cite{vangoor2017fuse} filesystem
that copies the entire visible tree into a new branch at each checkpoint. DeltaFS, the filesystem
component of DeltaBox~\cite{dong2026deltabox}, freezes the writable overlay layer at each checkpoint
and retains every layer. ContextFS~\cite{contextfs}, also based on FUSE, stores workspace files in a
content-addressed object store and deduplicates content across checkpoints. Crab~\cite{wu2026crab}
combines ZFS snapshots~\cite{Bonwick2003ZFS} with CRIU~\cite{criu} process images and selects state
to save during each model request based on filesystem and process changes. Crab uses ZFS, whereas
the other methods and NoCP use ext4. Like BranchFS and DeltaFS, \Sys triggers a checkpoint after
each mutating tool call (\texttt{bash}, \texttt{write}, or \texttt{edit}). \Sys-Base completes
checkpointing before the next model request. \Sys-Opt overlaps checkpointing with model inference
but finishes it before the next tool call.

\textbf{Workloads.} \textbf{For end-to-end evaluation,} we use real coding-agent tasks to measure
checkpoint efficiency and task completion (Figure~\ref{fig:eval-real} and
Table~\ref{tab:eval-rollback}). We randomly select 25 tasks from
Terminal-Bench~\cite{merrill2026terminalbench}, SWE-bench Verified~\cite{jimenez2024swebench},
SWE-Marathon~\cite{desai2026swemarathon}, and FrontierSWE~\cite{frontierswe}, using task category
and compilation requirements as selection criteria (Table~\ref{tab:eval-workloads}).
\emph{Compilation} tasks produce native code, \emph{Maintenance} tasks repair or extend projects,
\emph{Greenfield} tasks implement programs from scratch, and \emph{Interpreted} tasks repair Python
projects. Each task runs three times in Pi~1.2.0~\cite{pi} with
DeepSeek-V4.1-Flash-1017~\cite{deepseek2026v41flash1017} to account for variation in LLM-driven
execution~\cite{bjarnason2026randomness,yao2025taubench,yang2024sweagent}. \textbf{For breakdown
analysis,} we construct five controlled update sequences of 15 consecutive \emph{steps} each for
fmt~\cite{fmt}, git~\cite{git}, ripgrep~\cite{ripgrep}, and zstd~\cite{zstd}, and 40 for
Poco~\cite{poco}. Each step applies one upstream change, followed by an incremental build and a
fixed subset of the project's tests. Fixed source updates and tool invocations support mechanism and
policy comparisons without variation from LLM-generated actions (Figures~\ref{fig:eval-build}
and~\ref{fig:eval-policy}).

\begin{table}[t]
  \centering\footnotesize
  \caption{Real coding-agent tasks. Runtime ranges are measured without checkpointing.}
  \label{tab:eval-workloads}
  \setlength{\tabcolsep}{3pt}
  \begin{tabular}{@{}llrr@{}}
    \toprule
    \textbf{Category} & \textbf{Source} & \textbf{Tasks} & \textbf{Time (min)} \\
    \midrule
    Compilation & Terminal-Bench            & 11 & 3--31 \\
    Maintenance & SWE-bench, SWE-Marathon   &  9 & 2--9 \\
    Greenfield  & SWE-Marathon, FrontierSWE &  2 & 19--80 \\
    Interpreted & SWE-bench                 &  3 & 3--9 \\
    \bottomrule
  \end{tabular}
\end{table}

\subsection{Checkpoint Efficiency}
\label{ssec:eval-checkpoint}

\begin{figure}[htbp]
  \centering
  \includegraphics[width=0.985\columnwidth]{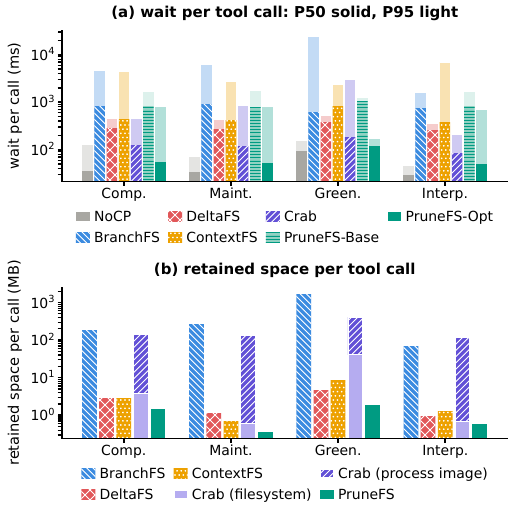}
  \caption{Wait and retained space per tool call on the real tasks, by task group:
  Compilation (Comp.), Maintenance (Maint.), Greenfield (Green.), and Interpreted
  (Interp.). In (a), solid bars are medians and light bars are 95th percentiles; in (b),
  retained space is divided by each run's tool calls.}
  \label{fig:eval-real}
\end{figure}

Figure~\ref{fig:eval-real} shows the retained space and the wait per tool call on the real tasks,
where \Sys retains the least space while performing on par with the baselines. Retained space is the
total disk growth over a run, including both checkpoints and unreferenced state such as \Sys's
Sidecar.

\begin{figure}[htb]
  \centering
  \includegraphics[width=0.985\columnwidth]{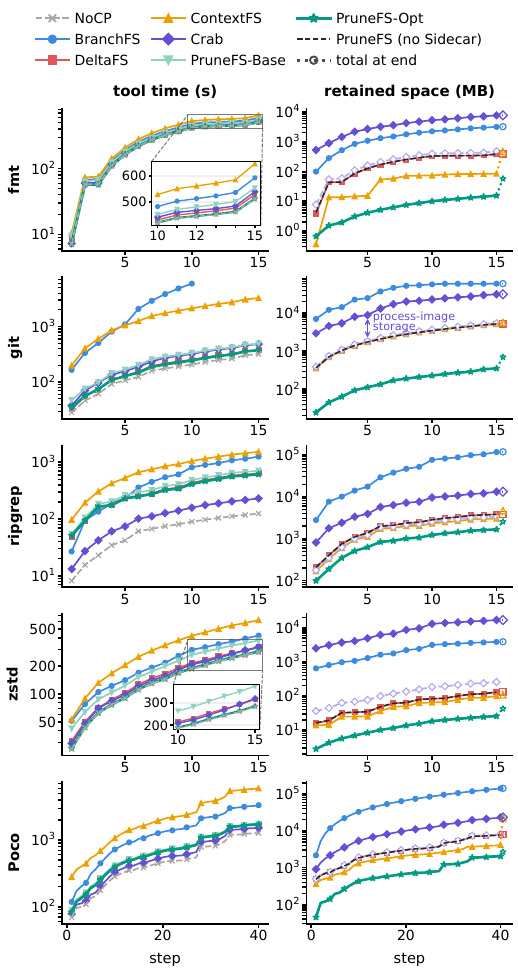}
  \caption{Cumulative tool time and retained space on scripted builds. Light Crab markers
  omit process images; hollow markers (total at end) add unreferenced state such as
  the Sidecar.}
  \label{fig:eval-build}
\end{figure}

\textbf{\Sys retains the least space.} On the real tasks, \Sys retains only 0.4--1.9\,MB per tool
call, the least in all four task groups (Figure~\ref{fig:eval-real}(b)), reducing retained space by
77.1\% on average across the four baselines. DeltaFS and ContextFS save every build-artifact version
and retain 1.6--4.6$\times$ as much, while BranchFS copies the whole tree and Crab attaches process
images, retaining 2--3 orders of magnitude more, with Crab's file storage alone 1.2--21$\times$
larger.

\begin{figure}[htbp]
  \centering
  \includegraphics[width=0.985\columnwidth]{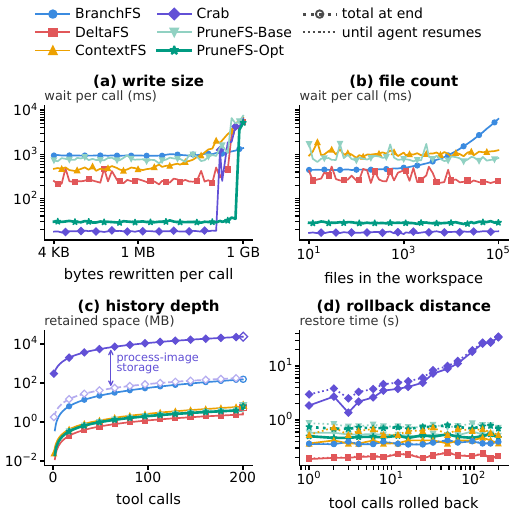}
  \caption{Wait per call, retained space, and restore time as one factor varies. Points are
  medians. In (d), solid lines show filesystem restore and dotted lines include resuming the
  agent.}
  \label{fig:eval-scale}
\end{figure}

Figure~\ref{fig:eval-build} reproduces this gap on identical sequences of edits, builds, and tests
and shows that \textbf{the gap comes from the Sidecar}. At the end of all five projects \Sys retains
the least space, from 1.3$\times$ to more than two orders of magnitude less than the baselines. With
the Sidecar off, \Sys retains as much as DeltaFS, and turning it on cuts the retained space by
33--87\%, for example from 5.3 to 0.7\,GB on git. Without build artifacts, in contrast, \Sys is on
par with the baselines, as 200 checkpoints of a 4\,KB write retain 4.1\,MB, between DeltaFS's
2.4\,MB and ContextFS's 6.1\,MB (Figure~\ref{fig:eval-scale}(c)).

\textbf{\Sys performs on par with the baselines.} On the real tasks, \Sys-Base saves synchronously
and waits 790--1,046\,ms per call, whereas \Sys-Opt runs the save during model inference, which cuts
the wait by about 90\% to 51--122\,ms, on par with Crab (84--184\,ms) and no higher than the
254--885\,ms of the other baselines (Figure~\ref{fig:eval-real}(a)). Compared with NoCP, \Sys-Opt
adds only about 20\,ms to the median call, and over a whole run its checkpoint waits account for
1.2\% of run time, on par with Crab (3.5\%) and no higher than the other baselines (3.6--16.4\%). On
the scripted builds, the tool time of \Sys-Opt is likewise on par with the baselines, the shortest
on fmt, git, and zstd and second only to Crab on ripgrep and Poco (Figure~\ref{fig:eval-build}),
where Crab leads thanks to its ZFS workspace, which rewrites a file without a full copy.
BranchFS exhausts its time budget on git after step 10, where its tool-time curve ends.

Figure~\ref{fig:eval-scale} further shows that \Sys keeps the wait from degrading as a tool call
writes more. The wait of \Sys-Opt stays near 30\,ms while a call rewrites up to 615\,MB or the
workspace holds up to 100k files. This is because \Sys, like DeltaFS, freezes the upper layer in
place at a checkpoint and copies no data (\S\ref{ssec:publish}), leaving the written data to the
kernel's background writeback. Only when a call writes close to 1\,GB does the wait grow, as disk
writeback falls behind.

\subsection{Runtime Overhead}
\label{ssec:eval-overhead}

\begin{figure}[htbp]
  \centering
  \includegraphics[width=0.985\columnwidth]{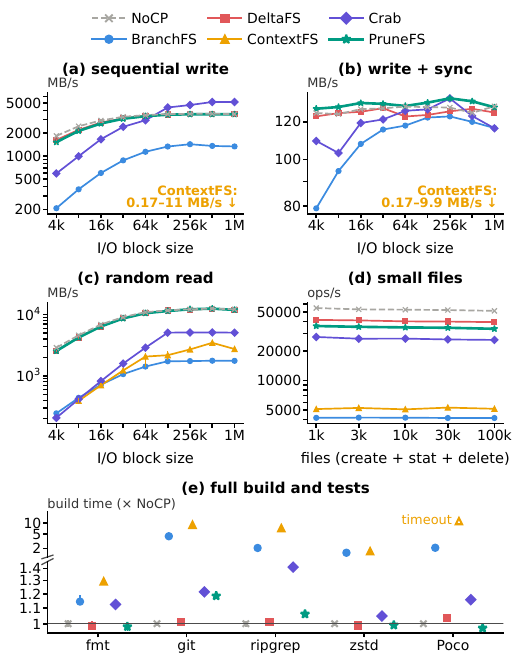}
  \caption{Filesystem throughput and build time in a tool call.}
  \label{fig:eval-paths}
\end{figure}

Figure~\ref{fig:eval-paths} shows file I/O and build time in a tool call under \Sys-Opt, with lower
overhead than most baselines.

\textbf{Metadata operations cost as much as on the baselines.} In Figure~\ref{fig:eval-paths}(d),
\Sys creates, stats, and deletes small files at 66\% of NoCP's throughput, ahead of Crab (51\%) and
of BranchFS and ContextFS (below 10\%). Only DeltaFS (76\%) is ahead of \Sys, a gap that comes from
\Sys recording the provenance of every create and delete and that closes when the recording is
turned off. The routing table, on the other hand, adds no visible cost, as a stat takes 2.1\,$\mu$s
in both the Sidecar and the Main Stack, the same as on DeltaFS, which has no routing table
(Tables~\ref{tab:eval-w4m-base} and~\ref{tab:eval-w4m-sys}), and traversing a directory tree and
running \texttt{git status} take 1.3$\times$ as long as on NoCP, both better than on most baselines.
This is because, unlike the FUSE filesystems, \Sys resolves lookups in the kernel and caches each
file's owner in its inode.

\begin{table}[htbp]
\begingroup\input{tables/eval-w4m-base}\par\endgroup
\vspace{2ex}
\begingroup\input{tables/eval-w4m-sys}\par\endgroup
\end{table}

\textbf{File I/O runs close to NoCP.} In Figure~\ref{fig:eval-paths}(a)--(c), the fio throughput of
\Sys nearly coincides with that of NoCP, whereas most baselines fall far below it at small block
sizes. In Figure~\ref{fig:eval-paths}(e), a full build with its tests takes 0.97--1.18$\times$ as
long as on NoCP, less than on most baselines. ContextFS times out on Poco at 1,500\,s.
Tables~\ref{tab:eval-w4m-base} and~\ref{tab:eval-w4m-sys} show that the Sidecar is far faster on
partial writes, taking 13--14\,$\mu$s, because it modifies a file in place, whereas the Main Stack
and DeltaFS first copy the whole file up from its frozen layer and take 50--74\,ms. The Main Stack
is faster when overwriting, renaming onto, or unlinking a 1\,MB file, because the old version stays
in the frozen layer and needs no freeing, whereas the Sidecar frees it in place as ext4 does, though
within 10\% of NoCP.

\subsection{Replacement Under Limited Slots}
\label{ssec:eval-replacement}

\begin{figure}[htbp]
  \centering
  \includegraphics[width=0.95\columnwidth]{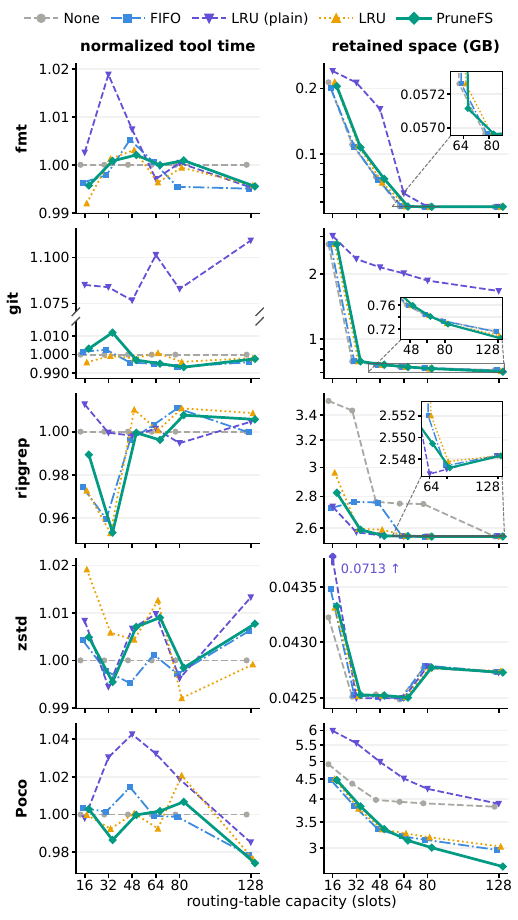}
  \caption{Tool time (normalized to None at the same capacity $N$) and retained space of \Sys
  on the scripted builds under different policies. FIFO and LRU admit only a candidate larger
  than its victim; LRU~(plain) omits this check.}
  \label{fig:eval-policy}
\end{figure}

Figure~\ref{fig:eval-policy} shows the tool time and retained space of the scripted builds under
different policies as the routing-table capacity $N$ grows from 16 to 128 slots. Compared with None
(no replacement), FIFO, and LRU, \Sys's policy saves the most space without adding overhead.

\textbf{Cost-aware replacement saves more space than the other policies.} On fmt and zstd, all
policies retain the same space beyond 64 slots, because merging a subtree into a single route
(\S\ref{ssec:rule}) lets their outputs fit in at most 69 and 47 routes. Poco instead needs more than
128 slots, because its builds emit many individual file routes across existing target directories.
At 128 slots, \Sys's policy retains 2.69\,GB on Poco, which is 9\%, 11\%, and 31\% less than FIFO,
LRU, and LRU~(plain), and it leads at 64 slots or more. With fewer slots, it is on par with the best
policy, and at 32 slots, for example, it retains the least space of all policies on fmt.

\textbf{\Sys's policy replaces accurately without being overly conservative.} LRU and FIFO replace a
route only for a larger candidate. This keeps them from evicting a route twice, but makes them
overly conservative. On Poco at 128 slots, they evict only 41 and 55 routes per run, so less
valuable routes keep their slots. \Sys's policy evicts 107 routes there, also without evicting any
twice, and retains 9--11\% less space. Without such a check, replacement is not accurate.
LRU~(plain) replaces a route for any candidate and, on git at 128 slots, evicts 167 routes more than
once per run. Repeated evictions keep moving objects back into the Main Stack, where the next
checkpoint records them again, so it retains 2.3--3.0$\times$ as much space as None on git at
32--128 slots and takes 8--11\% more tool time. Because \Sys's policy replaces accurately, its
replacement adds very little overhead, and its tool time is on average within 1\% of None's.

\textbf{More slots cannot substitute for replacement.} On Poco, \Sys's policy with 48 slots retains
3.36\,GB, less than the 3.83\,GB of None with 128 slots. On ripgrep, it retains 2.59\,GB with 32
slots, also less than the 2.75\,GB of None with 80 slots. In addition, slots are not free. On git,
growing the table from 32 to 128 slots under None reduces the retained space by only a further 9\%,
while it adds 5\% to the tool time.

\subsection{Task Completion with Rollback}
\label{ssec:eval-tasks}

Table~\ref{tab:eval-rollback} shows that agents on \Sys complete about as many tasks as on the
baselines and that a rollback costs little.

\input{tables/eval-rollback}

\textbf{Agents complete as many tasks as on the baselines.} To reduce the effect of LLM
nondeterminism, every task runs three times, and completion is the share of runs that pass. For
rollback runs, the rollback point lies 40--60\% into a task and is fixed by a seed, so it is the
same for all methods. Without a rollback, the two configurations of \Sys complete 79.7\% and 82.6\%
of all tasks, within the baselines' 75.4--88.4\%. With one rollback they complete 79.7\% and 85.5\%,
again within their 72.5--87.0\%, so all methods are on the same level. A restore discards the build
artifacts in the Sidecar, yet completion does not drop. On the Compilation tasks it is 75.8\% and
78.8\% with a rollback, no lower than the 66.7\% and 72.7\% without one. These artifacts regenerate
cleanly from the restored sources on the agent's next build. Across all \Sys restores, every tree
matches its target checkpoint file by file except for these artifacts.

\textbf{Static rules cannot replace write provenance.} Applied offline to the same real-task runs,
static rules that combine each project's \texttt{.gitignore} with common artifact suffixes and build
directories cover only 37.6\% of Sidecar bytes at rollback and 31.8\% of admitted routes per task on
average. They mainly miss extensionless executables and outputs generated outside common build
directories. Worse, under these rules, eight Compilation rollbacks would lose 1,867 files (324\,MB)
that \Sys retains. Most of them belong to a prebuilt toolchain that the agent downloaded and
unpacked, for which the agent also wrote a linker script named \texttt{libc.so} by hand. No build
can reproduce such files after a rollback.

\textbf{A rollback costs little, regeneration included.} The cost of a rollback has two parts,
restoring the filesystem and regenerating the discarded outputs. Restoring the filesystem takes only
0.5--0.6\,s and does not grow with rollback distance (Figure~\ref{fig:eval-scale}(d)), and the agent
resumes after 0.7\,s (Table~\ref{tab:eval-rollback}(a)), within the baselines' 0.2--3.9\,s. For
regeneration, the scripted builds without LLM inference give the worst case because the first build
after a restore regenerates all discarded outputs at once, taking 12--54\,s (29.4\,s on average,
Table~\ref{tab:eval-rollback}(b)). On the real tasks, however, the agent typically edits code before
rebuilding after a restore, so regeneration rarely occurs as a separate step. Only 14\% of the
Compilation runs regenerate separately right after resuming, taking less than 2\,s (under 1\% of the
whole run), while in the remaining runs regeneration merges into later builds of the task. With the
same rollback points for all methods, agents on \Sys run for a further 194--205\,s after they resume
(Table~\ref{tab:eval-rollback}(c)), on par with the 197\,s of DeltaFS, which saves every file and
regenerates nothing, and below the 243--359\,s of the other baselines, showing that regeneration
does not noticeably lengthen a run end to end.

%% file: tables/eval-w4m-base.tex
\centering\evaltablefont
\caption{File-operation microbenchmark for NoCP and the baselines. Each tool call performs one operation
on 4\,KB or 1\,MB blocks or files (medians of three runs).}
\label{tab:eval-w4m-base}
\evaltablerules
\setlength{\tabcolsep}{0pt}
\newcommand{\pairgap}{3pt}
\newcommand{\methodgap}{5.5pt}
\newcommand{\method}[1]{\multicolumn{2}{c@{\hspace{\methodgap}}}{#1}}
\newcommand{\sizes}[1]{\multicolumn{1}{c@{\hspace{\pairgap}}}{4\,KB} & \multicolumn{1}{c@{\hspace{#1}}}{1\,MB}}
\begin{tabularx}{\columnwidth}{@{}X@{\hspace{\methodgap}}*{4}{r@{\hspace{\pairgap}}r@{\hspace{\methodgap}}}r@{\hspace{\pairgap}}r@{}}
\toprule
\evalmidhead{2}{\fontsize{7}{8.4}\selectfont\textbf{Item}} & \method{NoCP} & \method{BranchFS} & \method{DeltaFS} & \method{ContextFS}
 & \multicolumn{2}{c@{}}{Crab\rlap{\evalnote{\dagger}}} \\
\cmidrule(r{\methodgap}){2-3} \cmidrule(r{\methodgap}){4-5} \cmidrule(r{\methodgap}){6-7} \cmidrule(r{\methodgap}){8-9} \cmidrule{10-11}
 & \sizes{\methodgap} & \sizes{\methodgap} & \sizes{\methodgap} & \sizes{\methodgap} & \sizes{0pt} \\
\midrule
\evalblock{11}{Data path (MB/s, $\uparrow$)}
Seq.\ write & 1,730 & 2,660 & 209 & 1,130 & 1,550 & 2,660 & 2.25 & 254 & 676 & 5,500 \\
Write + sync & 84.9 & 84.5 & 21.2 & 11.7 & 81.9 & 39.6 & 2.09 & 54.1 & 23.9 & 9.78 \\
Rand.\ write & 2,470 & 5,090 & 244 & 1,950 & 2,150 & 5,140 & 158 & 629 & 669 & 7,120 \\
Seq.\ read & 4,050 & 12,800 & 4,050 & 13,000 & 3,550 & 12,700 & 207 & 872 & 1,610 & 14,100 \\
Rand.\ read & 3,840 & 12,600 & 3,890 & 12,800 & 3,330 & 13,200 & 208 & 869 & 1,530 & 14,000 \\
\addlinespace
\evalblock{11}{Metadata ($\mu$s per file, $\downarrow$)}
Create & 26.2 & 392 & 279 & 1,240 & 38.3 & 400 & 426 & 2,230 & 33.3 & 199 \\
Stat & 1.65 & 1.76 & 116 & 119 & 2.06 & 2.17 & 134 & 146 & 2.28 & 2.39 \\
Unlink & 7.69 & 124 & 180 & 409 & 9.85 & 125 & 138 & 144 & 26.7 & 53.1 \\
\addlinespace
\evalblock{11}{Files an earlier checkpoint holds ($\downarrow$)}
Save wait (ms) & n/a & n/a & 833 & 946 & 260 & 244 & 12,800 & 1,710 & 18.4 & 16.2 \\
Overwrite ($\mu$s) & 40.4 & 650 & 433 & 2,600 & 49.5 & 425 & 524 & 2,510 & 30.6 & 250 \\
Partial write ($\mu$s) & 5.82 & 6.20 & 346 & 1,580 & 50,300 & 66,900 & 440 & 2,080 & 18.6 & 30.2 \\
Rename onto ($\mu$s) & 80.5 & 677 & 737 & 2,460 & 50.8 & 421 & 750 & 2,950 & 76.9 & 333 \\
Unlink ($\mu$s) & 10.9 & 111 & 203 & 210 & 26.8 & 14.5 & 202 & 230 & 28.2 & 64.7 \\
Retained (KB) & n/a & n/a & 551 & 9,770 & 4.17 & 1,030 & 8.20 & 1,030 & 426 & 7,760 \\
\bottomrule
\end{tabularx}
\par\smallskip
\begin{minipage}{\columnwidth}\evaltablefont
n/a: not applicable. \evalnote{\dagger}Crab runs on ZFS because its snapshots require ZFS; the other methods run on ext4.
ZFS is faster than ext4 on some 1\,MB operations and slower on small and synchronous writes.
\end{minipage}

%% file: tables/eval-w4m-sys.tex
\centering\evaltablefont
\caption{File-operation microbenchmark for \Sys in its Main Stack and its Sidecar, measured as in
Table~\ref{tab:eval-w4m-base}.}
\label{tab:eval-w4m-sys}
\evaltablerules
\setlength{\tabcolsep}{0pt}
\newcommand{\pairgap}{4.5pt}
\newcommand{\stackgap}{8pt}
\newcommand{\configgap}{11pt}
\newcommand{\stack}[2]{\multicolumn{2}{c@{\hspace{#1}}}{#2}}
\newcommand{\sizes}[1]{\multicolumn{1}{c@{\hspace{\pairgap}}}{4\,KB} & \multicolumn{1}{c@{\hspace{#1}}}{1\,MB}}
\begin{tabularx}{\columnwidth}{@{}X@{\hspace{\configgap}}r@{\hspace{\pairgap}}r@{\hspace{\stackgap}}r@{\hspace{\pairgap}}r@{\hspace{\configgap}}r@{\hspace{\pairgap}}r@{\hspace{\stackgap}}r@{\hspace{\pairgap}}r@{}}
\toprule
\evalmidhead{3}{\fontsize{7}{8.4}\selectfont\textbf{Item}} & \multicolumn{4}{c@{\hspace{\configgap}}}{\Sys-Base} & \multicolumn{4}{c@{}}{\Sys-Opt} \\
\cmidrule(r{\configgap}){2-5} \cmidrule{6-9}
 & \stack{\stackgap}{Main Stack} & \stack{\configgap}{Sidecar} & \stack{\stackgap}{Main Stack} & \stack{0pt}{Sidecar} \\
 & \sizes{\stackgap} & \sizes{\configgap} & \sizes{\stackgap} & \sizes{0pt} \\
\midrule
\evalblock{9}{Data path (MB/s, $\uparrow$)}
Seq.\ write & 1,460 & 2,650 & 1,450 & 2,680 & 1,450 & 2,680 & 1,470 & 2,650 \\
Write + sync & 85.7 & 50.0 & 82.4 & 78.1 & 76.8 & 50.4 & 78.7 & 73.0 \\
Rand.\ write & 2,040 & 5,160 & 2,020 & 5,160 & 2,040 & 5,150 & 2,020 & 5,160 \\
Seq.\ read & 3,510 & 13,100 & 3,510 & 12,700 & 3,540 & 12,600 & 3,540 & 12,900 \\
Rand.\ read & 3,380 & 13,000 & 3,340 & 12,700 & 3,390 & 13,000 & 3,370 & 13,300 \\
\addlinespace
\evalblock{9}{Metadata ($\mu$s per file, $\downarrow$)}
Create & 44.4 & 405 & 43.2 & 403 & 44.3 & 406 & 43.2 & 401 \\
Stat & 2.07 & 2.16 & 2.06 & 2.16 & 2.08 & 2.18 & 2.11 & 2.14 \\
Unlink & 12.3 & 128 & 11.7 & 128 & 12.3 & 129 & 11.8 & 128 \\
\addlinespace
\evalblock{9}{Files an earlier checkpoint holds ($\downarrow$)}
Save wait (ms) & 693 & 688 & 712 & 804 & 0 & 0 & 0 & 0 \\
Overwrite ($\mu$s) & 55.4 & 440 & 52.9 & 688 & 55.6 & 433 & 61.0 & 666 \\
Partial write ($\mu$s) & 58,500 & 66,600 & 13.2 & 13.9 & 58,600 & 74,100 & 13.3 & 13.8 \\
Rename onto ($\mu$s) & 61.6 & 437 & 104 & 715 & 61.7 & 435 & 106 & 734 \\
Unlink ($\mu$s) & 30.1 & 17.5 & 18.5 & 118 & 30.1 & 17.5 & 18.5 & 121 \\
Retained (KB) & 4.20 & 1,030 & 0.109 & 1.75 & 4.20 & 1,030 & 0.109 & 1.75 \\
Background save (ms) & n/a & n/a & n/a & n/a & 720 & 698 & 704 & 792 \\
\bottomrule
\end{tabularx}

%% file: tables/eval-rollback.tex
\begin{table}[htbp]
\centering\scriptsize
\caption{Rollback cost and task completion. Run time after a restore is the median from
resumption to end, regeneration included. Rollback points (40--60\%) are fixed across methods.}
\label{tab:eval-rollback}
\evaltablerules
\setlength{\tabcolsep}{0pt}
\sisetup{table-format=3.2, table-number-alignment=center, table-align-text-after=false, mode=text}
\sisetup{reset-text-series=false, text-series-to-math=true}
\newcommand{\allrow}{\bfseries}
\DeclareRobustCommand{\tblmark}[1]{\tikz[remember picture,overlay]\coordinate(#1);}
\definecolor{siftshade}{gray}{0.93}
\newsavebox{\rollbacktable}
\sbox{\rollbacktable}{%
\begin{tabular*}{\columnwidth}{@{\extracolsep{\fill}}l*{6}{S}@{}}
\toprule
 & {\evalmidhead{2}{BranchFS}} & {\evalmidhead{2}{DeltaFS}} & {\evalmidhead{2}{ContextFS}} & {\evalmidhead{2}{Crab}}
 & \multicolumn{2}{@{}l@{}}{\tblmark{shadeA}\hfill\Sys\hfill\tblmark{shadeR}} \\
\cmidrule{6-7}
 & & & & & {Base} & {Opt} \\
\midrule
\evalblock{7}{(a) Restore (s)}
Until the agent resumes & 0.55 & 0.21 & 0.54 & 3.88 & 0.70 & 0.71 \\
\quad own restore & 0.54 & 0.20 & 0.37 & 2.83 & 0.48 & 0.48 \\
\quad resuming the agent & 0.01 & 0.01 & 0.17 & 1.05 & 0.22 & 0.23 \\
\addlinespace
\evalblock{7}{(b) First build after a scripted restore (s)}
fmt & 0.0 & 0.0 & 0.0 & 0.0 & 53.8 & 54.1 \\
git & 978.8\rlap{\evalnote{\dagger}} & 0.3 & 4.7 & 0.3 & 15.4 & 15.3 \\
ripgrep & 0.3 & 0.3 & 0.4 & 0.1 & 46.0 & 45.0 \\
zstd & 1.2 & 0.9 & 21.0\rlap{\evalnote{\dagger}} & 0.9\rlap{\evalnote{\ddagger}} & 12.4 & 12.5 \\
Poco\rlap{\evalnote{\S}} & 9.1 & 11.1 & 19.5 & 1.5 & 20.3 & 20.3 \\
\addlinespace
\evalblock{7}{(c) Run time after a restore (s)}
Compilation & 378.3 & 255.0 & 432.6 & 250.9 & 292.6 & 270.4 \\
Maintenance & 263.0 & 180.7 & 240.1 & 265.7 & 168.9 & 179.9 \\
Interpreted & 204.3 & 184.4 & 191.0 & 207.4 & 154.2 & 93.4 \\
\textbf{All tasks} & \allrow 359.2 & \allrow 197.0 & \allrow 256.0 & \allrow 243.0 & \allrow 204.7 & \allrow 194.4 \\
\addlinespace
\evalblock{7}{(d) Completion without a rollback (\%)}
Compilation & 66.7 & 78.8 & 54.5 & 78.8 & 66.7 & 72.7 \\
Maintenance & 96.3 & 96.3 & 96.3 & 96.3 & 88.9 & 96.3 \\
Interpreted & 100.0 & 100.0 & 88.9 & 100.0 & 100.0 & 77.8 \\
\textbf{All tasks} & \allrow 82.6 & \allrow 88.4 & \allrow 75.4 & \allrow 88.4 & \allrow 79.7 & \allrow 82.6 \\
\addlinespace
\evalblock{7}{(e) Completion with one rollback (\%)}
Compilation & 69.7 & 81.8 & 45.5 & 69.7 & 75.8 & 78.8 \\
Maintenance & 92.6 & 92.6 & 96.3 & 100.0 & 88.9 & 88.9 \\
Interpreted & 100.0 & 88.9 & 100.0 & 77.8 & 66.7 & 100.0 \\
\textbf{All tasks}\tblmark{shadeB} & \allrow 82.6 & \allrow 87.0 & \allrow 72.5 & \allrow 82.6 & \allrow 79.7 & \allrow 85.5 \\
\bottomrule
\end{tabular*}}%
\begin{tikzpicture}[remember picture,overlay]
  \coordinate (shadeTL) at ([xshift=-3pt,yshift=1.75ex]shadeA);
  \coordinate (shadeBR) at ([yshift=-0.75ex]shadeB);
  \fill[siftshade] (shadeTL) rectangle (shadeR |- shadeBR);
\end{tikzpicture}%
\usebox{\rollbacktable}
\par\smallskip
\begin{minipage}{\columnwidth}\scriptsize
\evalnote{\dagger}BranchFS and ContextFS cannot create the named pipe of make's jobserver, so these builds
run serially. \evalnote{\ddagger}Eight source files came back with contents newer than the target's,
because ZFS keeps mmap-ed pages cached when it rolls back a mounted dataset.
\evalnote{\S}Poco's build step first reconfigures the project, so it takes time on every method after a
restore.
\end{minipage}
\end{table}

%% file: body/limitations.tex
\section{Limitations}
\label{sec:limitations}

\Sys{} relies on the agent to regenerate omitted files after rollback. DeepSeek-V4.1-Flash did so in
our experiments. Smaller models that struggle with regeneration are outside our scope, as they are
unlikely to complete build-based tasks. \Sys checkpoints only workspace files at tool-call
boundaries (\S\ref{ssec:scope}), leaving running processes and remote service calls outside its
rollback scope. These can be handled by combining \Sys with process checkpointing~\cite{criu} and
compensating actions~\cite{guo2026planarian,patil2024goex}. \Sys maintains a linear history,
discarding later checkpoints on rollback. Since frozen layers are immutable and each checkpoint
saves its own routing table (\S\ref{ssec:publish}), \Sys can adopt branching
checkpoints~\cite{wang2026branchfs,xu2026statefork} for parallel exploration, with branches sharing
frozen layers but maintaining separate Sidecars.

%% file: body/related-work.tex
\section{Related Work}
\label{sec:related}

\textbf{Revertible agent environments.} Snapshotting
filesystems~\cite{hitz1994wafl,Bonwick2003ZFS,rodeh2013btrfs} and isolation
mechanisms~\cite{kim2013mbox,lamprou2026try} support rollback but are unaware of agent execution
boundaries. Recent systems therefore make an agent's environment revertible at three levels. At the
filesystem level, YoloFS~\cite{zhong2026yolofs} stages mutations until the user commits them and
snapshots intermediate states so that the agent can correct itself, BranchFS~\cite{wang2026branchfs}
gives each exploration path a copy-on-write branch that commits atomically to its parent, and
ContextFS~\cite{contextfs} stores checkpoints as content-addressed objects that are deduplicated
across checkpoints. At the sandbox level, DeltaBox~\cite{dong2026deltabox} (via DeltaFS) and
StateFork~\cite{xu2026statefork} build on OverlayFS layers, Planarian~\cite{guo2026planarian} and
Crab~\cite{wu2026crab} pair ZFS snapshots with CRIU~\cite{criu}, and TClone~\cite{huang2026tclone}
forks entire GUI workspaces; all capture process state along with files. At the agent-runtime level,
AgentRewind~\cite{zhuang2026agentrewind} aligns checkpoints with the agent's context, and
Planarian~\cite{guo2026planarian} and GoEX~\cite{patil2024goex} undo calls to remote services with
compensating actions. These systems focus on saving state faster and more completely, yet they place
every write in the history, so checkpoints swell with the build artifacts that toolchains regenerate
repeatedly. \Sys instead first decides which state belongs in the history and versions only
essential files.

\textbf{Deciding what to keep.} A few systems do decide what to keep, but they decide by name.
Versioning filesystems~\cite{santry1999elephant,muniswamy2004versionfs} retain or exclude files by
file name, directory, extension, or process name, and such static rules are prone to both false
positives and false negatives under the changing workloads of agents, excluding files the agent
edited or retaining files its toolchain can regenerate. Coding agents either record only the files
their edit tools change~\cite{claudecode-ckpt,aider-git} and cannot roll back files modified by the
commands they launch, or snapshot the whole worktree but skip paths that Git
ignores~\cite{gemini-ckpt,cline-ckpt}, where modifications likewise cannot be rolled back.
Crab~\cite{wu2026crab} skips or narrows a turn's checkpoint based on its OS-visible effects,
TideSand~\cite{li2026tidesand} checkpoints a sandbox only before tool calls that may cause resource
contention and rolls back to rerun them later when contention occurs,
CBV~\cite{muniswamy2009cbv} creates
versions at causal boundaries, and intrusion-recovery systems~\cite{goel2005taser,kim2010retro} undo
only tainted actions; although they observe writes, none of them decides which paths need not be
kept. \Sys decides omission by write provenance: it omits a path only if all writes to it came from
registered toolchains (\S\ref{sec:method2}). The agent's next build regenerates omitted paths
(\S\ref{ssec:sidecar-restore}).

%% file: body/conclusion.tex
\section{Conclusion}

We present \Sys, a filesystem for selective checkpointing in coding-agent workspaces. \Sys keeps
selected regenerable outputs available during execution but outside checkpoint history, reducing
recurring storage and update costs. It combines checkpointed and unversioned branches in a unified
namespace, preserving agent edits and preventing obsolete output versions from reappearing on
rollback. \Sys uses write provenance to select omissions without agent inference and a bounded,
cost-aware routing policy to balance expected savings against replacement costs. Omission decisions
and checkpoint processing overlap with model inference to reduce waiting. On real coding-agent
tasks, \Sys reduces total retained space by 77.1\% on average over the four baselines, while
checkpoint waits take only 1.2\% of run time, on par with them. Rollbacks rarely need an extra
regeneration step, which takes under 1\% of a run. These results show that selective checkpointing
and agent regeneration reduce preservation costs while supporting consistent rollback.